\documentclass[conference]{IEEEtran}
\IEEEoverridecommandlockouts

\usepackage{amsmath}
\usepackage{array}
\usepackage{booktabs}
\usepackage{multirow}
\usepackage{cite}
\usepackage{float}
\usepackage{graphicx}
\usepackage{url}
\usepackage{amssymb}
\usepackage{tikz}
\usetikzlibrary{arrows.meta,decorations.pathmorphing,decorations.pathreplacing}

\usepackage{acronym}
\acrodef{ALS}   {amyotrophic lateral sclerosis}
\acrodef{ASR}   {automatic speech recognition}
\acrodef{CER}   {character error rate}
\acrodef{DASR}  {dysarthric \ac{ASR}}
\acrodef{CP}    {cerebral palsy}
\acrodef{dev.}  {development}
\acrodef{H}     {high}
\acrodef{ICA}   {in-context adaptation}
\acrodef{L}     {low}
\acrodef{M}     {medium}
\acrodef{MSD}   {motor speech disorder}
\acrodef{PD}    {Parkinson's disease}
\acrodef{SAP}   {speech accessibility project}
\acrodef{SI}    {speaker independent}
\acrodef{TTST}  {test-time self-training}
\acrodef{UAS}   {UASpeech}
\acrodef{VL}    {very low}
\acrodef{WER}   {word error rate}
\acrodef{WERR}  {word error rate reduction}

\newcommand{\speakercontextdiagram}{%
\resizebox{\columnwidth}{!}{%
\begin{tikzpicture}[
    font=\sffamily\footnotesize,
    sample/.style={rounded corners=2pt, draw=blue!55!black, fill=blue!8,
      line width=0.7pt, minimum width=1.25cm, minimum height=0.58cm,
      align=center},
    segment/.style={rounded corners=2pt, draw=green!45!black, fill=green!12,
      line width=0.7pt, minimum height=0.48cm, align=center},
    arrow/.style={-{Stealth[length=2mm]}, line width=0.8pt,
      draw=blue!60!black},
    stitch/.style={draw=green!45!black, line width=0.6pt, line cap=round,
      decorate, decoration={zigzag, segment length=3pt, amplitude=0.7pt}}
]
    \draw[fill=orange!16, draw=orange!60!black, line width=0.7pt]
      (0.55,2.10) circle (0.22);
    \draw[fill=orange!12, draw=orange!60!black, line width=0.7pt]
      (0.17,1.67) .. controls (0.32,1.92) and (0.78,1.92) .. (0.93,1.67)
      -- (1.07,1.20) -- (0.03,1.20) -- cycle;
    \node[align=center] at (0.55,0.72) {speaker with\\dysarthria};

    \draw[arrow] (1.15,1.65) -- (1.80,1.65);
    \node[sample] at (2.55,1.65) {sample\\8 s};
    \node[sample] at (4.00,1.65) {sample\\12 s};
    \node[sample] at (5.45,1.65) {sample\\6 s};
    \node[align=center] at (6.45,1.65) {$\cdots$};
    \draw[decorate, decoration={brace, mirror, amplitude=4pt},
      draw=blue!55!black, line width=0.6pt] (1.95,1.05) -- (6.90,1.05);
    \node[align=center] at (4.45,0.55) {individual utterances from one speaker};

    \draw[arrow] (7.00,1.65) -- (7.75,1.65);
    \draw[draw=green!45!black, line width=0.7pt, rounded corners=2pt]
      (7.95,1.25) rectangle (12.75,2.05);
    \node[segment, minimum width=0.75cm] at (8.45,1.65) {8 s};
    \node[segment, minimum width=0.85cm] at (9.35,1.65) {12 s};
    \node[segment, minimum width=0.75cm] at (10.25,1.65) {6 s};
    \foreach \x in {8.84,9.79,10.65} {
      \draw[stitch] (\x,1.65) -- ++(0.24,0);
    }
    \node[align=center] at (11.05,1.65) {$\cdots$};
    \node[segment, minimum width=1.35cm] at (11.90,1.65) {context};
    \node[align=center] at (10.35,0.55) {concatenated same-speaker recording};
\end{tikzpicture}%
}}

\title{Long-Context Adaptation and Test-Time Self-Training for ASR on Dysarthric Speech}

\author{\IEEEauthorblockN{Robert Flynn, Wing-Zin Leung, Heidi Christensen, Anton Ragni}
\IEEEauthorblockA{Department of Computer Science, University of Sheffield, United Kingdom}\thanks{\copyright{} 2026 IEEE. Personal use of this material is permitted. Permission from IEEE must be obtained for all other uses, in any current or future media, including reprinting/republishing this material for advertising or promotional purposes, creating new collective works, for resale or redistribution to servers or lists, or reuse of any copyrighted component of this work in other works. For the purpose of open access, the author has applied a Creative Commons Attribution (CC BY) license to any Author Accepted Manuscript version arising.}}

\begin{document}

\maketitle

\begin{abstract}
Recognition of dysarthric speech remains challenging, partly because substantial variation in articulation, phonation, speaking rate, and rhythm makes it difficult for ASR systems to generalise from speakers seen during training to unseen speakers at test time. Unlike short utterances, long-form recordings naturally provide repeated examples from the same speaker, creating an opportunity for speaker-specific adaptation from the current recording at test time. However, dysarthric speech data is scarce, and naturally long-form data is not available for this domain. The Speech Accessibility Project dataset provides many short utterances from each speaker, so concatenating utterances from the same speaker provides a practical way to create long-form dysarthric speech recordings. This allows the benefit of long-form data to be studied by applying and comparing two recently proposed long-form ASR adaptation methods, on dysarthric speech: in-context adaptation (ICA) and test-time self-training (TTST). ICA uses very long input sequences, allowing the ASR model to adapt implicitly based on the context, whereas TTST updates the model on its own predictions on the test recording. These methods are unsupervised at test time and rely only on audio from the current recording. While both approaches improve recognition in all evaluated settings, the results show that TTST works best zero-shot, before dysarthric-speech fine-tuning, reducing WER by up to 18.8\% relative, while ICA works best after fine-tuning, with average relative WER reductions of up to 18\%. Analysis shows that gains vary across disorders, with relative WER reductions from adaptation exceeding 25\% for ALS speakers after fine-tuning. These findings demonstrate the utility of long-form data for adaptation to dysarthric ASR.
\end{abstract}


\vspace{-0.25em}
\section{Introduction}
\vspace{-0.25em}
Dysarthria is a type of \acf{MSD} that reflects abnormalities in motor movements required for speech production due to lesions of the central or peripheral nervous system~\cite{Duffy2019}. Although \acf{ASR} systems have achieved impressive performance on typical speech datasets, \ac{DASR} performance is constrained by high inter- and intra-speaker variability inherent in dysarthric speech \cite{rudzicz2012using} and limited public availability of dysarthric data \cite{christensen2014automatic}. This high variability may limit the effectiveness of training on larger and more diverse datasets that have driven ASR progress in other areas~\cite{radford2022robust,chan2021speechstew}. Humans can also struggle with this type of variability, but can often learn to adapt to a given speaker after repeated exposure. For example, the effects of listener familiarity~\cite{landa2014association,van2018impact}, listener experience and proficiency~\cite{patel2007influence,depaul2000longitudinal}, speech task, and impairment severity on intelligibility are well documented. This provides a natural motivation for adaptation methods for \ac{DASR} that use repeated examples from a given speaker to adapt models at inference time. This is the direction investigated in this work.

Much of the recent work on \ac{DASR} has focused on learning more robust representations of dysarthric speech, with the aim of improving generalisation across speakers despite this variability and limited data. One example is the use of text-to-speech synthesis for data augmentation, where generated dysarthric speech increases the coverage of the training data~\cite{leung2024training,soleymanpour2024accurate,leung2025text}. Other work leverages representations learned by self-supervised models on more readily available non-disordered speech, integrating them into recognition or assessment pipelines~\cite{hu2024self,cadet2024study, yue2020autoencoder}. Additional modalities have also been used to better capture dysarthric speech production patterns, including articulatory features~\cite{yue2025end} and visual representations of word utterances~\cite{shahamiri2021speech}.

As highlighted above, previous \ac{DASR} research has been shaped by the limited scale and structure of available dysarthric speech datasets. The \ac{UAS} dataset \cite{kim2008dysarthric} 
and TORGO dataset \cite{Rudzicz2011} 
are widely used in \ac{DASR} studies. Together, these datasets are relatively small, with 23 dysarthric participants and limited variation in transcripts and vocabulary. 
In contrast, the recently released \ac{SAP} dataset~\cite{zheng2024fine}, introduced for the Interspeech 2025 challenge~\cite{zheng2025sap}, provides a substantially larger resource, with 424 unique speakers and 334 hours of speech. This creates new opportunities to study methods that focus on adaptation based on many examples from a given speaker.

There has also been work on adapting \ac{DASR} systems to specific speakers. These approaches differ in whether they require labelled target-speaker data. Supervised enrolment-based methods, including fine-tuning and acoustic-model adaptation~\cite{christensen2012adaptive,shor2019personalizing,takashima2020two}, data or speaker selection~\cite{Xiong2020,christensen2014automatic}, and meta-learning approaches~\cite{wang2020improved}, can adapt model parameters to a target speaker, but require labelled utterances, which can be impractical. Speaker-conditioning methods, such as i-vector and x-vector approaches, instead use unlabelled target-speaker audio to condition recognition~\cite{geng2022speaker, baskar2022speaker, geng2025homogeneous}. This information is often compressed into a fixed-dimensional speaker representation. Additional target-speaker speech may stabilise this representation~\cite{geng2025homogeneous}, but the acoustic model does not keep learning from each new example in a similar manner to supervised adaptation.

\begin{figure}[t!]
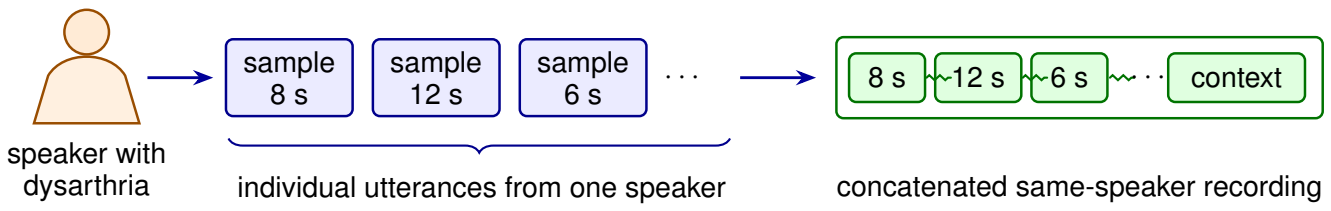

    \centering
    \speakercontextdiagram    
    \caption{Illustration of how long-form recordings are formed from short samples.}
    \label{fig:sampleconcat}
    \vspace{-0.5em}
\end{figure}

This work explores two approaches from prior work \cite{flynn2026beyond, flynn2024selftrain} on non-disordered speech that provide unsupervised adaptation at test time. Both approaches are motivated by the idea that adaptation should improve as more examples from a target speaker become available. Specifically, these methods are \acf{ICA} \cite{flynn2026beyond} and \acf{TTST} \cite{flynn2024selftrain}. These methods were designed for long-form data; however, available dysarthric speech datasets primarily contain short utterances. Therefore, as illustrated in Figure~\ref{fig:sampleconcat}, we take advantage of the large number of utterances available from each speaker in the \ac{SAP} dataset to form long recordings by concatenating utterances from that speaker. The aim of this work is to to explore how well the methods generalise to dysarthric speech across different model configurations and adaptation conditions. Our contributions are as follows:

\begin{itemize}
    \item We show \ac{DASR} improves when the methods can use over 20 minutes of speech from a given speaker at test time.
    \item We compare \ac{ICA} and \ac{TTST} on dysarthric speech before and after fine-tuning, demonstrating \ac{TTST} gives the largest gains before fine-tuning on dysarthric speech, while \ac{ICA} gives the strongest gains after fine-tuning.

    \item We show that while additional pretraining lowers overall \ac{WER}, it can reduce the relative benefit of \ac{ICA}. In certain challenging cases, this allows the 1-epoch model to match or outperform the 6-epoch model.

    \item We analyse how adaptation gains vary by speech severity and neurological aetiology, showing that they are not uniform across speaker groups and can exceed 25\% relative \ac{WERR}.

    \item We conduct an analysis showing that the two adaptation approaches use long-form dysarthric speech differently. \ac{ICA} benefits primarily by adapting recognition towards a given speaker, whereas \ac{TTST} also adapts more generally towards the dysarthric speech domain.
\end{itemize}
Finally, all models and code are made available here\footnote{\url{https://github.com/robflynnyh/long-context-adaptation-for-dysarthric-asr}}.

\section{Method}
This section describes the two adaptation methods investigated. Both methods adapt a Conformer architecture~\cite{gulati2020conformer}.

\subsection{In-Context Adaptation}
This method passes long contiguous spectrogram chunks to the \ac{ASR} model during training and evaluation, allowing adaptation to take place within the model's context window. While most \ac{ASR} systems use inputs shorter than 30 seconds, we train and evaluate with sequences over 20 minutes long.
In the case of this work the input to the models is a series of concatenated utterances from a given speaker. Previous work \cite{flynn2026beyond, flynn2024context} has shown that contemporary ASR systems can benefit from context lengths of up to 20 minutes, with the largest improvements happening for the most out-of-domain data. This investigation examines whether such findings generalise to dysarthric speech which differs significantly from the domains studied in \cite{flynn2026beyond, flynn2024context}.

\subsection{Adaptation Through Self-Training}
\begin{figure}[t!]
\centering
\includegraphics[width=0.9\columnwidth]{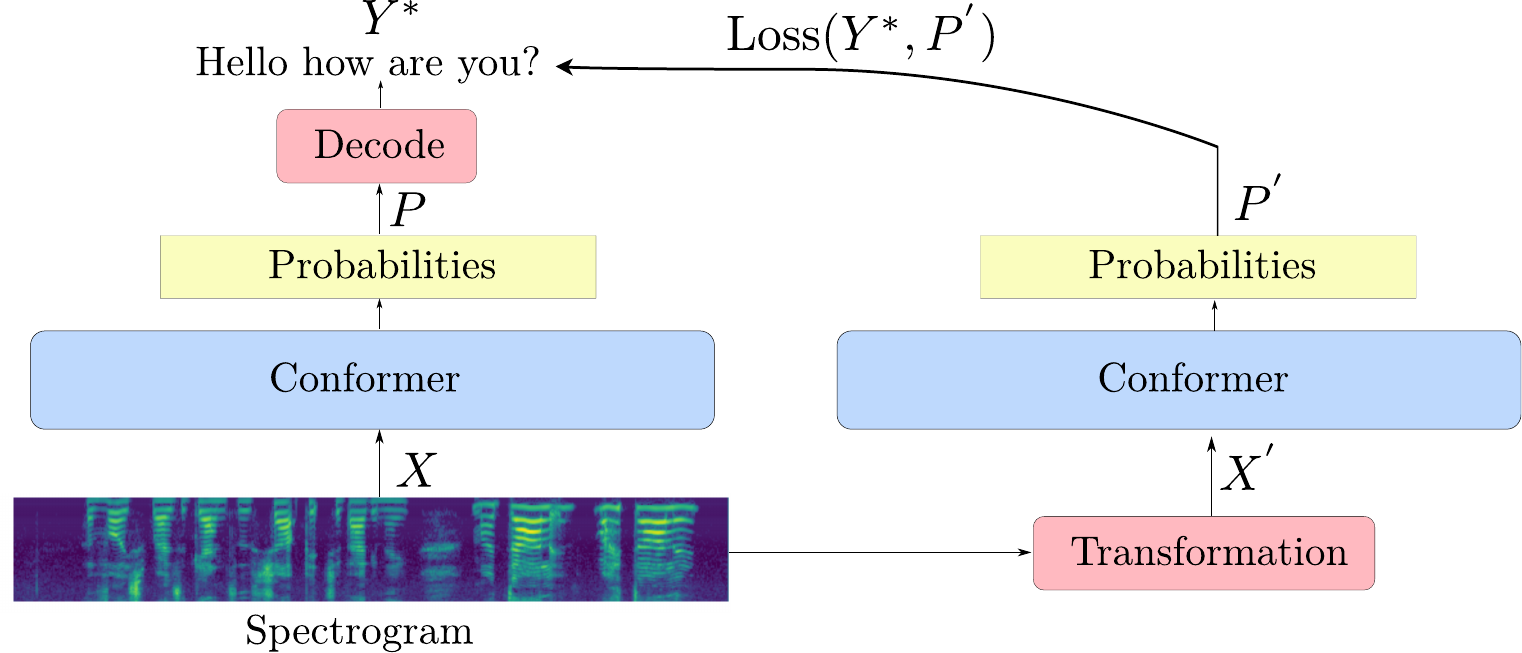}
\caption{Depiction of the test-time self-training approach.}
\label{fig:ttst}
\end{figure}
\ac{TTST} presents an alternative method for adapting to long-form recordings. This approach follows the method proposed in \cite{flynn2024selftrain} and trains the ASR model on its own predictions at test time over multiple segments of a recording. Specifically, a long-form recording is first segmented into chunks, then for each chunk a self-training update is performed. Here, the input is taken as a spectrogram
${X \in \mathbb{R}^{T\times C}}$ with $C$ channels and a length of $T$. An additional noised copy of $X$ is produced by applying a transformation where $X'=\mathrm{Transformation(X)}$. Both $X$ and $X'$ are passed through an ASR model obtaining a probability distribution ${\{P,P'}\} \in \mathbb{R}^{T\times V}$ where $V$ represents the model's vocabulary size. Finally, a label sequence $Y^*$ is produced through decoding $P$ and the model is updated by calculating the gradient of the $\mathrm{Loss \left(Y^*, P' \right)}$ w.r.t the weights. The process is depicted in Figure~\ref{fig:ttst}. After repeating this \ac{TTST} process for a fixed number of epochs over the recording, a final inference pass produces the transcript.

The transformation can be any augmentation; several were investigated in \cite{flynn2024selftrain}. The most stable approach from \cite{flynn2024selftrain}, which is used in this work is the frequency masking operation from SpecAugment \cite{park2019specaugment}. Here spans of the frequency axis of the input spectrogram are replaced with the mean of the input. 

\section{Experimental Setup}
\subsection{Modelling}

All experiments use the pretrained Conformer \cite{gulati2020conformer} based CTC \cite{graves2006ctc} acoustic models that were released as part of \cite{flynn2026beyond}. The checkpoints used in this work use 6 layers, a model dimension of 768, six attention heads with rotary position encoding \cite{su2024roformer}, and a 4096 token vocabulary size. Additionally, the self-conditioned variant of CTC is used \cite{nozaki2021relaxing}.

\subsection{Data}
\label{subsec:data}

The models used for adaptation are pretrained on the Spotify Podcast Dataset \cite{clifton2020podcasts}. This totals around 60K hours, with each podcast using an average length of around 30 minutes. For the zero-shot experiments the models only undergo supervised training on the (non-dysarthric) Spotify pretraining data.

For all evaluations and fine-tuning, the SAP data from the Interspeech 2025 challenge is used.
The \ac{SAP} dataset~\cite{zheng2024fine} (Version 2024-04-30) contains acoustic data from $424$ dysarthric speakers ($334$ hours of speech), with a diagnosis of \ac{PD} ($280$ speakers), \ac{ALS} ($70$), Down's syndrome ($33$), \ac{CP} ($27$) or stroke ($14$). Utterances recorded include spontaneous speech, digital assistant commands, and novel sentences. The dataset contains $369$ training and $55$ \ac{dev.} speakers; the test set is not yet publicly available~\cite{singh2025robust}. Therefore, as in~\cite{singh2025robust}, the dev set is used as the test set for this investigation. A Speech and Language Therapist perceptually rated dysarthric speakers in the \ac{SAP} dataset, but the ratings are not complete. Therefore, severity classes are determined objectively based on \ac{CER} of a wav2vec2.0 \cite{baevski2020wav2vec} model fine-tuned on the LibriSpeech 960h dataset \cite{panayotov2015librispeech} as in~\cite{zheng2024fine,singh2025robust}: \ac{VL} $<10$\%, \ac{L} $10$-$20$\%, \ac{M} $20$-$40$\% and \ac{H} $>40$\% \ac{CER} (to estimate speech intelligibility as an indicator of speech severity~\cite{leung2026towards}). An additional severity-stratified dev partition is created from the training set for tuning and early stopping during training. The data splits are speaker-independent.

\subsection{Training and Evaluation}
Full details of pretraining on the Spotify corpus are provided in \cite{flynn2026beyond}, as this work uses the pretrained models released as part of that study. Notably, for the experiments on \ac{ICA}, each context size investigated is a different model, trained \textit{and} evaluated at that context length. Context lengths are 10, 20, 40, 80, 160, 320, 650, and 1310 seconds; when reported in minutes in figures and tables, they are rounded to one decimal place. For pretraining/fine-tuning, the Madgrad optimiser \cite{defazio2022madgrad} is used with gradient clipping. A learning rate of $3e-3$ is used during pretraining and $5e-5$ is used during fine-tuning. All fine-tuning runs use 25 epochs on the SAP dataset \cite{zheng2025sap}, where it was observed that development \ac{WER} did not meaningfully decrease. Concatenation of utterances is done in a random order that is changed each epoch during fine-tuning, with a fixed ordering during evaluation.
For running evaluations on the long-form data, we use the buffered evaluation scheme described in \cite{flynn2026beyond}. Specifically, recordings are chunked into segments equal to the context size and a stride equal to $0.125\times$ the context. For each chunk, probabilities are taken only from the middle portion of the segment, ensuring each prediction has sufficient left- and right-hand-side context.

\subsection{Self-Training}
The hyperparameters for the self-training process follow those of \cite{flynn2024selftrain}. Specifically, a learning rate of $9e-5$ is used during self-training with a model sequence length of 164s. The concatenated recording is first segmented into overlapping chunks (with a stride of 20.48s) equal to the model's sequence length. Self-training is performed in a random order over the segments. For frequency masking, six frequency masks are applied per spectrogram, each with a maximum width of 34 bins. The number of \ac{TTST} epochs is tuned on the development data; for the pretrained models 5 epochs are used (same as in \cite{flynn2024selftrain}), whereas for the fine-tuned models 1 epoch is used.

\vspace{-0.5em}
\section{Experimental Results}
\begin{table}[t]
\centering
\caption{Zero-shot and fine-tuned WERs. Context denotes the input spectrogram length processed by the model for both ICA and TTST.}
\label{tab:overall}
\scriptsize
\setlength{\tabcolsep}{3pt}
\begin{tabular}{lcrrr}
\toprule
Pretrain ep. & TTST & Context & Zero-shot & Fine-tuned \\
\midrule
1 & & 0.2 min & 33.9 & 19.6 \\
1 & & 2.7 min & 31.6 & 16.5 \\
1 & \checkmark & 2.7 min & 26.0 & 15.3 \\
1 & & 21.8 min & 31.5 & 16.0 \\
\midrule
6 & & 0.2 min & 30.1 & 16.5 \\
6 & & 2.7 min & 28.8 & 14.8 \\
6 & \checkmark & 2.7 min & 23.4 & 14.0 \\
6 & & 21.8 min & 28.4 & 14.2 \\
\bottomrule
\end{tabular}

\end{table}

Table~\ref{tab:overall} shows overall absolute \acp{WER} for each approach. Two models are compared in this work in both a fine-tuned and zero-shot setup: a model pretrained for 1 epoch and a model pretrained for 6 epochs. The following subsections present the findings from the two adaptation techniques, across the different models and fine-tuning settings.

\subsection{In-Context Adaptation}
\begin{figure}[ht!]
    \centering
    \includegraphics[width=0.8\linewidth]{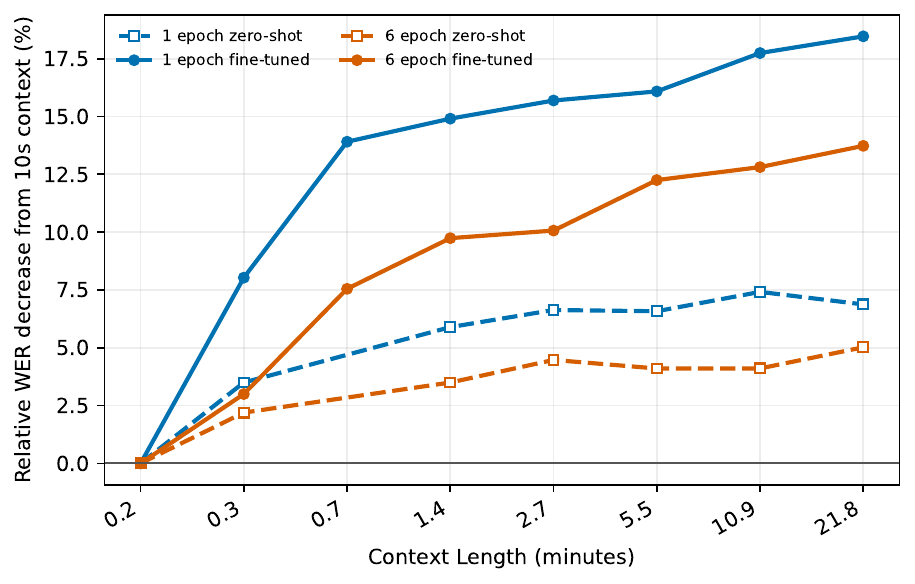}
    \caption{WER decrease relative to 10s context for 1-epoch and 6-epoch models before (dashed) and after fine-tuning on SAP.}
    \label{fig:overallWERR}
\end{figure}

Figure~\ref{fig:overallWERR} shows the \ac{WERR} on the SAP data at longer context sizes compared to the \ac{WER} when using 10s of context. As shown, the model benefits from having the full 21.8 minutes of context. This suggests that the model is using repeated instances from the same speaker to improve its transcription. As shown in Table~\ref{tab:overall} fine-tuning considerably improves the \ac{WER} of both models on this data, which is to be expected given the pretraining distribution. Interestingly, the longer context models improve more from fine-tuning than the shorter context models. This is clear from Figure~\ref{fig:overallWERR} where the 1-epoch zero-shot model shows a relative \ac{WERR} of around 7\% at 21.8 minutes of context, which increases to around 18\% after fine-tuning on the SAP data. A similar trend can be seen for the 6-epoch model. Another interesting finding is that, while the 6-epoch model shows a better overall \ac{WER} than the 1-epoch model, the 1-epoch model shows the greatest improvement from context both before and after fine-tuning. This suggests that repeating the number of epochs over the pretraining data may have worsened the model's ability to generalise using information in the context. Similar findings are found in \cite{singh2023transient} with \cite{hernandez2022scaling} showing that repeated data can damage induction heads \cite{olsson2022context} which are reported to be the mechanistic components behind in-context learning.

\subsubsection{Performance Across Different Severity Groups}
\begin{table}[t]
\centering
\caption{WER by severity group at 10s of context. Each result is 1 epoch / 6 epochs.}
\label{tab:severity-10s}
\scriptsize
\setlength{\tabcolsep}{3pt}
\begin{tabular}{@{}lrrr@{}}
\toprule
Severity & Spk. & Zero-shot & Fine-tuned \\
\midrule
VL (very low) & 27 & 20.59 / 17.45 & 10.87 / 8.26 \\
L (low) & 13 & 40.07 / 34.48 & 22.53 / 18.15 \\
M (medium) & 9 & 56.81 / 53.89 & 34.13 / 30.89 \\
H (high) & 6 & 85.74 / 82.61 & 58.97 / 57.67 \\
\bottomrule
\end{tabular}
\end{table}

 \begin{figure}[ht!]
      \centering
      \includegraphics[width=0.8\linewidth]{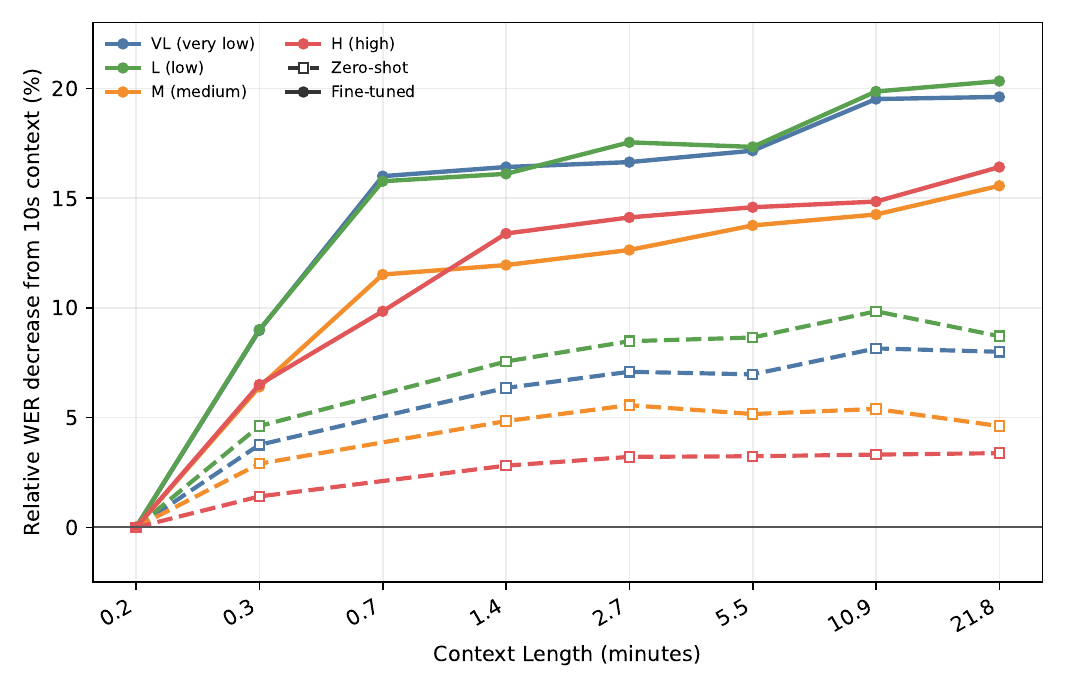}

      \includegraphics[width=0.8\linewidth]{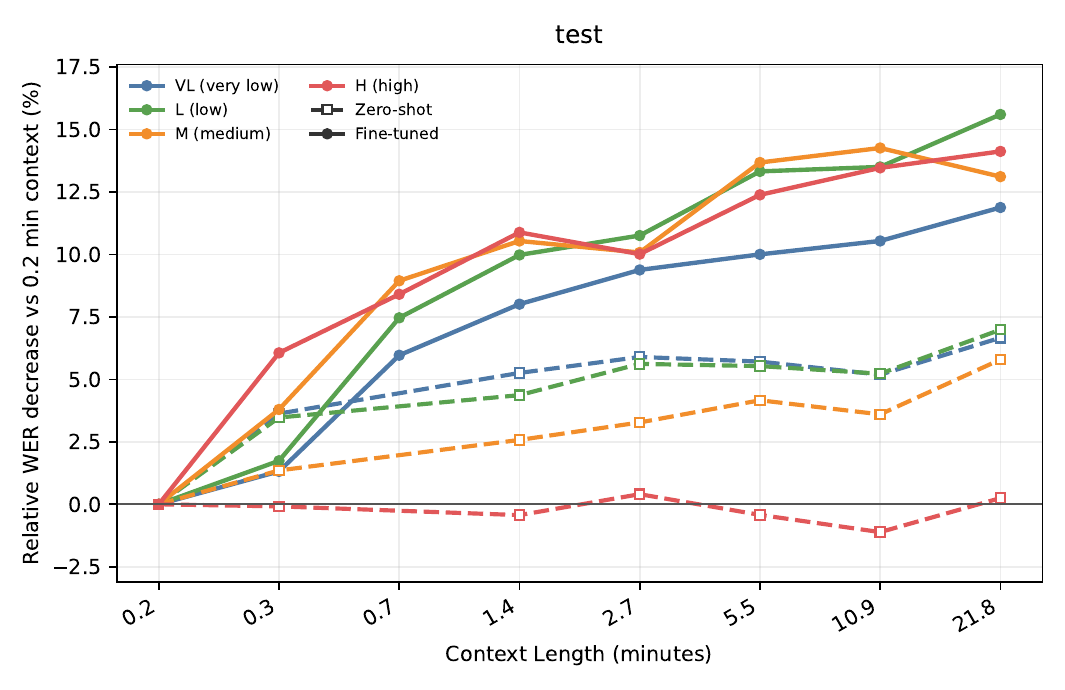}
      \caption{WER decrease compared to a model with 10s of context for the 1-epoch model (top) and the 6-epoch model (bottom).}
      \label{fig:severity-context}
  \end{figure}

Figure~\ref{fig:severity-context} groups the results from Figure~\ref{fig:overallWERR} by the speaker severity labels described in \S~\ref{subsec:data}, with absolute \ac{WER} shown in Table~\ref{tab:severity-10s}. For both models before fine-tuning the improvement from context is smallest for the medium and high severity group, with the largest improvement seen in the low group. Interestingly, the 6-epoch model shows no improvement at all for the high severity group. The breakdown shows that the gap between the 1-epoch and 6-epoch models in terms of improvement from context is mostly concentrated within this challenging group. Absolute \ac{WER} is still lower for the 6-epoch model across the different context sizes. The results show that fine-tuning on the SAP data enables \ac{ICA} in the high severity group for the 6-epoch model, with the model going from no improvement at all in this group to a 14.1\% \ac{WERR}. Improvements for the medium/high groups after fine-tuning are similar for both models, with the medium/low groups showing larger improvement in the 1-epoch model.

\begin{table}[ht!]
\centering
\caption{Zero-shot WER at different pretraining epochs for Rev16 with background noise at different SNRs compared to the high severity group (SAP H) from the SAP dataset.}
\label{tab:rev16-noise-sap-severity}
\begingroup
\scriptsize
\setlength{\tabcolsep}{2.0pt}
\renewcommand{\arraystretch}{0.9}
\begin{tabular}{@{}lllrrrrr@{}}
\toprule
\multirow{2}{*}{Epochs} & \multirow{2}{*}{Dataset} & \multirow{2}{*}{SNR (dB)} & \multicolumn{4}{c}{WER by context (min)} & \multirow{2}{*}{WERR (\%)} \\
\cmidrule(l){4-7}
& & & 0.2 & 0.3 & 2.7 & 21.8 & 21.8m vs 10s \\
\midrule
\multirow{6}{*}{1} & Rev16 & clean & 15.8 & 15.4 & 15.2 & 15.2 & 3.7 \\
 & Rev16 & -2.5 & 32.4 & 30.0 & 29.4 & 28.9 & 10.7 \\
 & Rev16 & -5 & 43.4 & 40.0 & 39.1 & 38.3 & 11.8 \\
 & Rev16 & -7.5 & 58.0 & 54.0 & 53.0 & 51.7 & 10.8 \\
 & Rev16 & -12.5 & 87.6 & 85.9 & 85.5 & 84.3 & 3.7 \\
 & SAP H & clean & 85.7 & 84.5 & 83.0 & 82.8 & 3.4 \\
\midrule
\multirow{6}{*}{6} & Rev16 & clean & 14.6 & 14.5 & 14.4 & 14.4 & 1.7 \\
 & Rev16 & -2.5 & 29.1 & 28.7 & 27.9 & 28.0 & 3.7 \\
 & Rev16 & -5 & 38.2 & 37.9 & 36.8 & 36.7 & 4.0 \\
 & Rev16 & -7.5 & 56.0 & 55.9 & 54.8 & 54.5 & 2.6 \\
 & Rev16 & -12.5 & 82.3 & 82.6 & 82.3 & 81.5 & 1.0 \\
 & SAP H & clean & 82.3 & 82.8 & 82.2 & 82.5 & -0.2 \\
\bottomrule
\end{tabular}
\endgroup

\end{table}

To further investigate the in-context generalisation gap an additional investigation is conducted in Table~\ref{tab:rev16-noise-sap-severity}. Here a collection of podcasts from the Rev16 benchmark \cite{radford2023robust} which can be considered in-domain to the pretraining data is evaluated with varying amounts of background noise (music) and compared against the \ac{WER} for the high severity group at different context lengths. The purpose of this investigation is to test whether the in-context generalisation gap between the models is specific to the type of variation in dysarthric speech or can be seen in other data when made sufficiently challenging through noise. As shown, adding noise to the podcast data can reproduce this dynamic. For example, with background music added at an SNR of -7.5 dB, the 6-epoch model has lower \ac{WER} than the 1-epoch model at 10s of context. However, the 1-epoch model improves more as context increases, reaching a lower absolute \ac{WER} at 21.8 minutes of context (51.7\% vs.\ 54.5\% for the 1-epoch and 6-epoch models). Similar results can be seen for the high severity group where the different models show a similar \ac{WER} at 21.8 minutes despite the 1-epoch model showing a higher \ac{WER} at 10s of context.
The \ac{WERR} column shows an additional trend: the improvement from context follows an inverted U-shaped pattern, increasing as the podcast data becomes more degraded by noise up to a point, before decreasing again. This builds on the findings of \cite{flynn2026beyond}, which show that out-of-domain data benefits most from longer context, by demonstrating that this benefit does not continue when the data becomes sufficiently out-of-domain.

\subsubsection{Performance Across Different Disorders}
\begin{table}[t]
\centering
\caption{WER by disorder at 10s. Results are 1 epoch / 6 epochs.}
\label{tab:aetiology-10s}
\scriptsize
\setlength{\tabcolsep}{3pt}
\begin{tabular}{@{}lrrrr@{}}
\toprule
Aetiology & Spk. & H Severity Spk. & Zero-shot & Fine-tuned \\
\midrule
Parkinson's & 35 & 1 & 30.44 / 26.75 & 17.85 / 14.62 \\
ALS & 9 & 2 & 41.05 / 36.62 & 18.90 / 16.09 \\
Down Syndrome & 4 & 1 & 65.93 / 62.78 & 39.58 / 37.85 \\
Cerebral Palsy & 4 & 2 & 54.03 / 49.46 & 35.00 / 32.42 \\
Stroke & 3 & 0 & 23.97 / 21.82 & 12.91 / 12.07 \\
\bottomrule
\end{tabular}
\end{table}

\begin{figure}[ht!]
\centering
\includegraphics[width=0.8\linewidth]{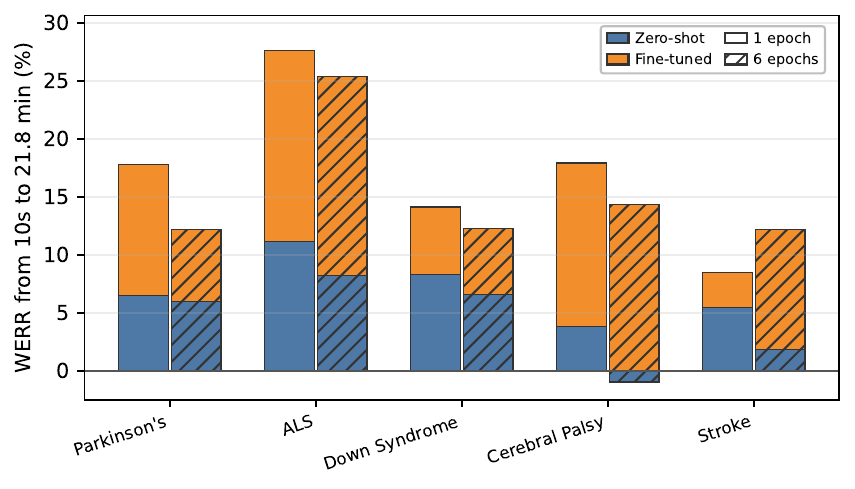}
\caption{Relative WERR from 10s to 21.8 minutes of context grouped by neurological aetiology. Results shown before/after fine-tuning for each model.}
\label{fig:aetiology-context}
\end{figure}

To analyse model performance across the neurological aetiologies represented in the SAP data, Table~\ref{tab:aetiology-10s} reports absolute \acp{WER} at 10s of context, while Figure~\ref{fig:aetiology-context} shows the relative \ac{WERR} obtained when increasing the context to the full 21.8 minutes for each group. The results show that the speakers with Cerebral Palsy on average see the least improvement, with a negative \ac{WERR} for the 6-epoch model. This is likely due to 2 out of the 4 speakers in this category belonging to the high severity group. The ALS speakers show the most benefit from longer contexts before and after fine-tuning. Notably, after fine-tuning the improvement from the full 21.8 minutes of context is very substantial at over 25\% relative, which is much larger than any of the other groups. Since most speakers belong to the Parkinson's group and each of the other disorder groups contains fewer than 10 speakers, these results should be interpreted as descriptive. Future analyses would benefit from more data from the other disorder groups to test whether these trends reflect disorder-specific differences in how models benefit from longer context.

\subsubsection{Extending Beyond 21.8 minutes of Context} As the models show improvement up to 21.8 minutes, a natural question is whether this trend would continue for models trained at longer contexts. To investigate this, the 6-epoch model is also evaluated before/after fine-tuning at 43.6 minutes of context. The results showed worse performance at 43.6 minutes, with around 1\% relative \ac{WER} increase when evaluated zero-shot and a 0.6\% relative increase after fine-tuning. We also ran a more controlled fine-tuning/evaluation setup, removing speakers with less than 43.6 minutes of data for both fine-tuning/evaluation. With this setup, the 43.6 minute model showed a small 0.6\% \ac{WERR} over 21.8 minutes on the test set, but was effectively tied on our development set. Thus, extending beyond 21.8 minutes of context did not bring meaningful gains from \ac{ICA}.

\vspace{0.5em}
\subsubsection{Alternative Concatenation Schemes}
\label{subsec:ica-concat}

\vspace{-0.5em}
\begin{table}[ht!]
\centering
\caption{Ablation on alternative concatenation schemes, using the fine-tuned 6-epoch model. *Default scheme.}
\label{tab:random-controls}
\begin{tabular}{@{}lrrrrr@{}}
\toprule
 & \multicolumn{4}{c}{Context (minutes)} & WERR (\%) \\
\cmidrule(l){2-5}
Concatenation & 0.2 & 0.3 & 2.7 & 21.8 & 21.8m vs 10s \\
\midrule
Same spk.* & 16.5 & 16.0 & 14.8 & 14.2 & 13.7 \\
Within severity & 17.8 & 17.4 & 17.8 & 17.8 & -0.3 \\
Random & 18.2 & 17.9 & 18.4 & 18.7 & -2.9 \\
\bottomrule
\end{tabular}
\end{table}

As illustrated in Figure~\ref{fig:sampleconcat}, the standard experiments concatenate utterances from the same speaker. Table~\ref{tab:random-controls} compares this same-speaker setting with two other concatenation schemes: within-severity, and random. Within-severity selects utterances from speakers in the same severity group to concatenate, and random selects utterances fully at random. Utterances are concatenated to match the context lengths in the same-speaker scheme, and the number of unique speakers per recording is matched between the within-severity and random schemes.

The results show the model does not benefit from the longer context in either of the other schemes. For fully random concatenation the model actively gets worse as the context is increased, while \ac{WER} for the within-severity scheme mostly stays the same. This demonstrates that the adaptation is specific to the speaker rather than general domain-level adaptation. The results also suggest that there are features shared between speakers in the same severity groups that the model is using. Similar trends were also observed when this ablation was performed with the zero-shot model.

\subsection{Test-Time Self-Training}
Overall results for the TTST approach are shown in Table~\ref{tab:overall}. The approach results in large \acp{WERR} of around 18\% in the zero-shot models. For the 6-epoch model, \ac{TTST} reduces \ac{WER} from 28.8\% to 23.4\%. Compared with labelled fine-tuning, which achieves a 48.6\% \ac{WERR} using around 247 hours of labelled data, TTST recovers 38.6\% of this improvement while using only unlabelled data from the current recording/speaker. In comparison to the \ac{ICA} approach, TTST results in much larger improvement in the zero-shot model. Additionally, the generalisation gap observed for \ac{ICA} between the 1-epoch and 6-epoch models is not present for TTST, with both models improving by a similar relative amount: 17.7\% and 18.8\% \ac{WERR} for the 1-epoch and 6-epoch models, respectively.

When performing TTST on the fine-tuned model the improvements from the method are smaller. In the 1-epoch model the \ac{WER} decreases from 16.5\% to 15.3\% (7.3\% \ac{WERR}), and in the 6-epoch model the \ac{WER} decreases from 14.8\% to 14\% (5.4\% \ac{WERR}). However, TTST was significantly less stable when applied after fine-tuning, meaning that only one epoch of adaptation could be used, compared with the five epochs used before fine-tuning. When TTST was run for more than one epoch after fine-tuning, the model effectively collapsed, with \ac{WER} increasing substantially. This is surprising, as collapse was not observed in the pretrained model, even when TTST was continued for as many as 20 epochs; instead, \ac{WER} simply plateaued after around five epochs.

\subsubsection{Performance Across Different Severity Groups}

\begin{table}[h!]
\centering
\caption{Improvement from TTST grouped by speaker severity. Results given as:  WER before TTST / relative WERR from TTST.}
\label{tab:ttst-severity}
\scriptsize
\setlength{\tabcolsep}{2.2pt}
\renewcommand{\arraystretch}{0.92}
\begin{tabular}{@{}lrrrr@{}}
\toprule
\multirow{2}{*}{Severity} & \multicolumn{2}{c}{1 epoch} & \multicolumn{2}{c}{6 epochs} \\
\cmidrule(lr){2-3}\cmidrule(l){4-5}
& Zero-shot & Fine-tuned & Zero-shot & Fine-tuned \\
\midrule
VL (very low) & 18.9 / 19.9 & 9.1 / 5.5 & 16.4 / 21.0 & 7.5 / 3.0 \\
L (low) & 36.7 / 25.5 & 18.6 / 8.7 & 32.5 / 25.8 & 16.2 / 6.3 \\
M (medium) & 53.4 / 11.6 & 29.8 / 10.3 & 52.1 / 19.2 & 27.8 / 6.5 \\
H (high) & 83.0 / 4.0 & 50.6 / 6.2 & 82.3 / 2.3 & 51.9 / 7.6 \\
\bottomrule
\end{tabular}
\end{table}

Table~\ref{tab:ttst-severity} shows the \ac{WER} for each severity group paired with the average \ac{WERR} attained for this group. These results indicate that TTST before fine-tuning provides the largest gains for the low- and very-low-severity groups, whereas TTST after fine-tuning benefits the medium- and high-severity groups most. One possible explanation for this shift is data coverage. The SAP dataset is dominated by the low- and very-low-severity groups, so fine-tuning is likely to adapt the model more strongly to these speakers, who are also easier to transcribe. As a result, TTST may have less remaining room to improve these groups after fine-tuning, while the medium- and high-severity groups retain a larger mismatch and therefore can benefit more from the additional speaker-specific adaptation.

\subsubsection{Performance Across Different Disorders}
\begin{table}[t]
\centering
\caption{Improvement from TTST grouped by disorder. Results given as:  WER before TTST / relative WERR from TTST.}
\label{tab:aetiology-ttst}
\scriptsize
\setlength{\tabcolsep}{2.2pt}
\renewcommand{\arraystretch}{0.92}
\begin{tabular}{@{}lrrrr@{}}
\toprule
Aetiology & \multicolumn{2}{c}{1 epoch} & \multicolumn{2}{c}{6 epochs} \\
  \cmidrule(lr){2-3}\cmidrule(l){4-5}
  & Zero-shot & Fine-tuned & Zero-shot & Fine-tuned \\
\midrule
Parkinson's & 28.4 / 19.6 & 15.2 / 7.8 & 25.5 / 21.1 & 13.3 / 5.2 \\
ALS & 36.3 / 22.2 & 14.1 / 14.2 & 34.4 / 23.3 & 13.2 / 8.6 \\
Down Syndrome & 60.5 / 0.5 & 34.4 / 3.9 & 60.3 / 7.3 & 33.2 / 3.6 \\
Cerebral Palsy & 52.1 / 7.5 & 29.1 / 2.5 & 49.6 / 5.5 & 28.9 / 5.5 \\
Stroke & 22.2 / 2.7 & 12.4 / 5.6 & 21.8 / 8.6 & 11.3 / 11.0 \\
\bottomrule
\end{tabular}
\end{table}

Table~\ref{tab:aetiology-ttst} presents the TTST results grouped by neurological disorder. ALS speakers show particularly large gains from TTST, especially in the zero-shot setting, mirroring the trend observed for \ac{ICA}. The Parkinson's group also shows improvements in a similar range to the ALS group, while the remaining disorders show more variable gains across settings.

\subsubsection{Longer Contexts Improve Test-Time Self-Training}
For \ac{ICA}, the model conditions on up to 21.8 minutes of context, with longer contexts not meaningfully improving performance. TTST conditions on the entire concatenated recording. To test whether TTST benefits from access to the full recording, we ablate limiting each recording to 21.8 minutes, matching the longest context length that provided meaningful gains for \ac{ICA}. For concatenated recordings longer than this a new recording is then formed. This ablation was performed using the 6-epoch model in the zero-shot setting. We found that when limiting the context to this size the model reached a \ac{WER} after adaptation of 25\% (12.4\% \ac{WERR}), compared to a \ac{WER} of 23.4\% (18.8\%) when able to use the entire context. This demonstrates that, unlike \ac{ICA}, TTST can benefit from more than 21.8 minutes of speaker-specific context on the dysarthric data. This is consistent with the findings of \cite{flynn2024selftrain}, which showed TTST can benefit from long-form recordings of over an hour.

\subsubsection{Alternative Concatenation Schemes} We repeat the alternative concatenation ablation from \S~\ref{subsec:ica-concat} for the TTST method, comparing same-speaker, within-severity, and random concatenation schemes. For this ablation the 6-epoch model was used in a zero-shot setup. The random and within-severity concatenation setups result in relative \acp{WERR} of 13.6\% and 12.0\%. For comparison, same-speaker concatenation results in an 18.8\% \ac{WERR}. These results suggest that TTST mainly adapts to the dysarthric speech domain, with some additional gain from same-speaker data. This contrasts with \ac{ICA} and may explain why TTST is less effective after fine-tuning, when much of the domain mismatch has already been reduced.

\section{Discussion and Conclusion}
This investigation compared two approaches to long-form adaptation for dysarthric speech. We also varied the number of pretraining epochs to examine its effect on generalisation. Overall, \ac{TTST} was most useful in the zero-shot setting, where the model had not been exposed to dysarthric speech, while \ac{ICA} gave the largest gains after dysarthric-speech fine-tuning. This suggests a practical recommendation: use \ac{TTST} when the model still has a large domain mismatch, and use \ac{ICA} once fine-tuning has reduced this mismatch and longer context can support speaker-specific adaptation.

Compared with the gains reported for these methods in \cite{flynn2024selftrain, flynn2026beyond}, TTST achieved improvements in a similar range to those reported for other out-of-domain data when applied to the zero-shot model on dysarthric speech. For \ac{ICA}, the gains before fine-tuning were smaller than those reported for many of the datasets in \cite{flynn2026beyond}. However, after fine-tuning on dysarthric speech, adaptation with this method produced average improvements of up to 18\%, which is larger than any of the gains reported for this method in \cite{flynn2026beyond}. When results were broken down by neurological aetiology, the gains were larger for some groups, with improvements of up to 28\% from \ac{ICA}. This demonstrates the value of having more context for the model to condition on for dysarthric speech.

The comparison between the models trained for 1 and 6 epochs highlighted a \textit{generalisation gap}, where the 1-epoch model often showed larger relative improvements from \ac{ICA} than the 6-epoch model. In specific cases, this allowed the 1-epoch model to reach a similar or lower \ac{WER} than the 6-epoch model after adaptation. This gap remained after fine-tuning, although it was reduced. These findings highlight the need to better understand how pretraining choices affect \ac{ICA} and generalisation to out-of-domain data on ASR tasks.

Finally, the experiments in this work evaluate methods on recordings made artificially long by concatenating samples from the same speaker. The findings show that these methods are very effective in this setting and can benefit from hundreds of utterances from a given speaker. However, the concatenated context is primarily acoustically related due to concatenation, meaning that the model cannot benefit from the long-range linguistic correlations shown to be useful in \cite{flynn2026beyond}. Future experiments would therefore benefit from naturally long-form data from dysarthric speakers, where these methods could utilise both linguistic and acoustic correlations in the data, potentially resulting in further improvements. However, such data is not currently available for dysarthric speech.

\section*{Acknowledgment}
\begingroup
\small
This work was supported by the Centre for Doctoral Training in Speech and Language Technologies (SLT) and their Applications funded by UK Research and Innovation [grant number EP/S023062/1]. For the purpose of open access, the author has applied a Creative Commons Attribution (CC BY) license to any Author Accepted Manuscript version arising.

OpenAI Codex was used to assist with drafting and editing portions of the manuscript text, and to assist with code used to prepare tables and figures. The authors reviewed and edited the resulting outputs and take full responsibility for the content of this paper.

\endgroup

\bibliographystyle{IEEEtran}
\bibliography{references}

\end{document}